\documentclass[10pt]{article}

\usepackage[style=modern]{qatlib-paper}

\hypersetup{
  pdftitle={Containing error propagation across quantum algorithm papers: from rebuilding proofs to formalization},
  pdfauthor={Ming-Yang Tan, Guo-Ping Guo, Zhao-Yun Chen}
}

\newcommand{\code}[1]{\texttt{#1}}
\newcommand{\Lean}{Lean~4}
\let\origsection\section
\RenewDocumentCommand{\section}{s o m}{%
  \IfBooleanTF{#1}{\origsection*{#3}}{%
    \ifnum\value{section}=2\FloatBarrier\fi
    \IfNoValueTF{#2}{\origsection{#3}}{\origsection[#2]{#3}}%
  }%
}

\paperlogo[25pt]{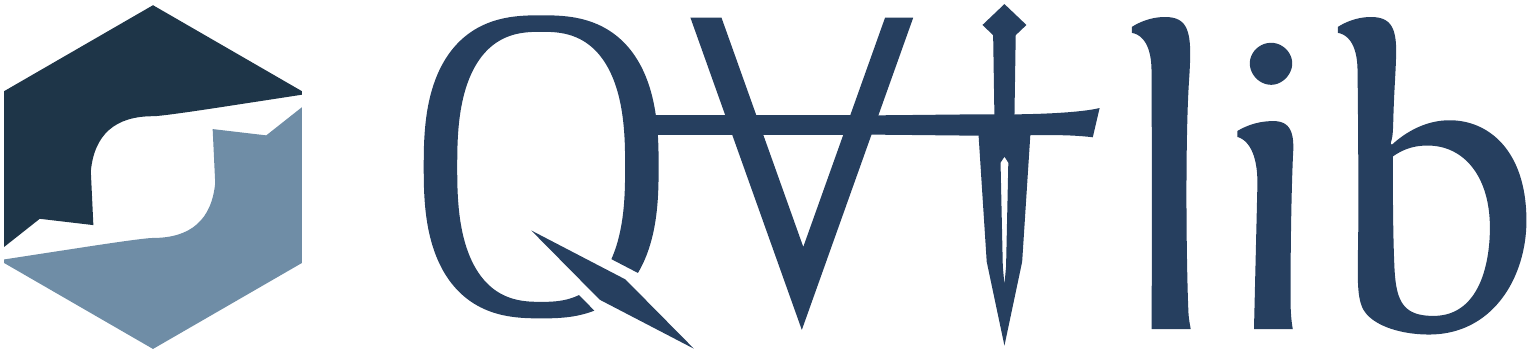}
\paperbadge{Preprint}
\papershorttitle{Containing error propagation across quantum algorithm papers}
\paperrepo{https://github.com/quantum-atlas-ai/qatlib}
\paperkeywords{Quantum algorithms, formal verification, Lean 4, AI for mathematics, citation analysis, scientific self-correction}

\title{Containing error propagation across quantum algorithm papers: from rebuilding proofs to formalization}

\author[1]{Ming-Yang Tan}
\author[1]{Guo-Ping Guo}
\author[2,*]{Zhao-Yun Chen}

\affil[1]{Laboratory of Quantum Information, University of Science and Technology of China, Hefei, Anhui 230026, China}
\affil[2]{Institute of Artificial Intelligence, Hefei Comprehensive National Science Center, Hefei, Anhui 230088, China}

\papercorrespondence{Zhao-Yun Chen}{chenzhaoyun@iai.ustc.edu.cn}
\date{}

\begin{document}
\maketitle

\begin{abstract}
Advances in AI for mathematics and formal proof assistants such as \Lean{} are rapidly transforming how theoretical results are developed and verified. Quantum algorithm research, where core guarantees rest on mathematical proofs, progresses by chaining together earlier theorems and subroutines under the assumption that published results can be reused directly. To test this assumption and trace how mathematical flaws propagate across papers, we formalize and check core quantum algorithm results in \Lean{} and analyze how citing works respond to flawed statements. We find that isolated single-step slips rarely compromise a paper's core algorithmic idea or main claim. By contrast, composition errors from combining components with mismatched assumptions account for three quarters of weakened or refuted main claims and can propagate across later works. Widespread error propagation has been contained not by public corrections, which remain rare, but by later authors rebuilding the required proofs within their own frameworks in nearly 90\% of substantive citing uses. However, rebuilding proofs case by case in natural language leaves published flaws unamended and makes direct reuse unreliable for both human researchers and AI agents. Moving from manual proof rebuilding to formalization turns this necessary reconstruction into a rigorous, machine-checked process that exposes hidden assumptions and contains error propagation. Anchoring formalized results in unified mathematical representations, as in our \Lean{} library Qatlib, further allows verified quantum components to be reused directly across papers.

\end{abstract}

\section{Introduction}
\label{sec:introduction}

For centuries, theoretical mathematics and computer science have relied on human-written proofs and peer review to establish new results. Today, interactive proof assistants such as \Lean{}, supported by large community libraries like Mathlib, offer a rigorous alternative~\citep{Lean4,Mathlib}. In Lean, definitions and theorems are written in a strict formal language, and a small, trusted software kernel checks every logical inference back to foundational mathematical axioms. Because no deductive step can be skipped and no unstated premise can enter a proof, any result accepted by the kernel is rigorously verified relative to its formal definitions and stated hypotheses. Writing these formal proofs manually, however, takes considerable time and effort, limiting their widespread use in everyday research.

Meanwhile, rapid advances in AI have pushed language models well beyond textbook and competition problems, enabling them to draft complex arguments and assist directly in active mathematical and scientific research~\citep{RomeraParedes2024FunSearch,Gottweis2026CoScientist,Huang2026UnitDistance,Guevara2026Graviton}. Despite these growing capabilities, they remain prone to hallucinations and subtle logical flaws, often generating arguments that look convincing on the surface but fail under close scrutiny~\citep{Dobriban2025AIStatistics,Pan2025QuantumManyBody}. Pairing language models with formal proof assistants offers a natural way forward: models can shoulder the heavy work of writing formal proofs, while the proof kernel guarantees mathematical rigor. Recent autoformalization frameworks build on this idea to translate published definitions and theorems into machine-verified proofs~\citep{FormalPapers,ProofLoom,PaperFormalizer,Yin2026AxQMLib}.

Unlike self-contained textbook problems, published theorems do not stand alone. They depend on chains of earlier results established in prior papers. Treating published results as building blocks assumes that cited claims can be reused directly. However, subtle errors and unstated assumptions sometimes slip past peer review without timely correction, putting later papers that build on them at risk~\citep{Greiffenhagen2024CheckingCorrectness,Grcar2013Corrections,Brent2021MathematicalErrors}. While error propagation across dependent results has been modeled theoretically~\citep{BenEliezer2023IsThisCorrect}, how citing papers handle flawed proofs in practice remains largely unexplored.

Quantum algorithm research relies heavily on such cross-paper modular reuse. From foundational routines for database search and phase estimation to modern frameworks for Hamiltonian simulation, linear-system solving, and quantum singular value transformation (QSVT), core guarantees of correctness and performance, such as asymptotic complexity and error bounds, rest directly on mathematical theorems~\citep{Grover,QPE,Berry2007SparseHamiltonians,Harrow2009HHL,Gilyen2019QSVT}. As algorithms grow more sophisticated, new papers combine earlier theorems, error bounds, and subroutines into larger constructions, often relying on their stated input assumptions implicitly. Understanding how flaws in published proofs behave and propagate across citations is therefore vital to building reliable quantum algorithms.

To establish this foundation, we develop Qatlib, a large-scale \Lean{} library built on Mathlib that unifies core quantum definitions, algorithmic constructions, and error bounds within a single machine-checked framework. Pairing this formalization effort with systematic citation tracking across works cataloged in the Quantum Algorithm Zoo~\citep{QuantumAlgorithmZoo} alongside foundational and recent works in physics and computer science, we move beyond raw citation counts to reconstruct how individual quantum theorems and constructions are actually used in subsequent papers.

\begin{figure}[p]
  \centering
  \includegraphics[width=0.98\textwidth,height=0.73\textheight,keepaspectratio]{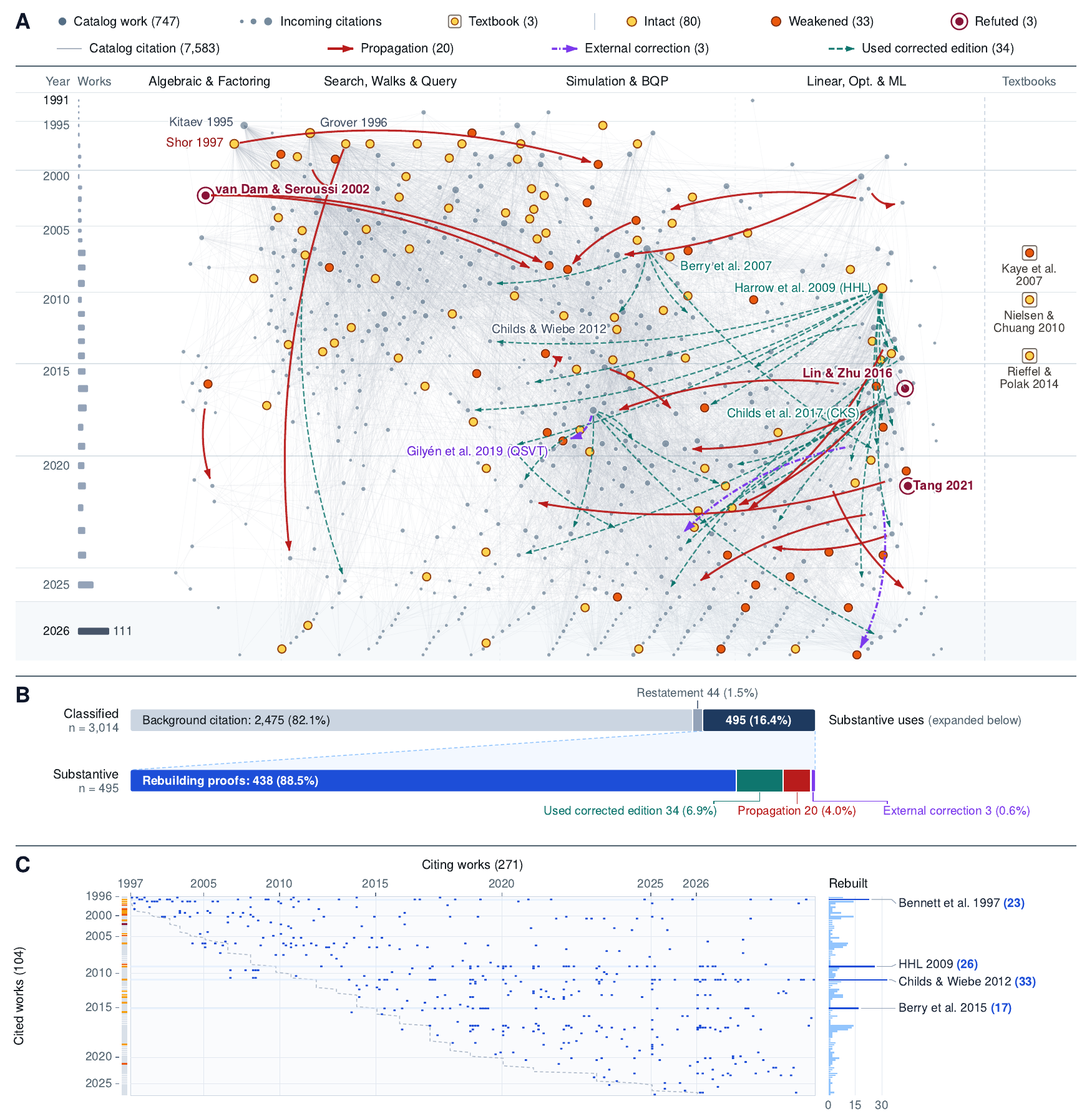}
  \caption{Containment of mathematical discrepancies across the quantum algorithm citation network from 1991 to 2026. \textbf{A.} Across 747 corpus works connected by 7,583 internal citations across four topical domains (with three monographs at right), discrepancies occur throughout the field yet mostly leave main claims intact (80 of 116, with node color denoting main-claim impact and gray marking other examined works). Within this dense web, trajectories of direct error propagation (20 red arcs), external corrections (3 purple arcs), and uses of corrected editions (34 green arcs) remain sparse. \textbf{B.} Breakdown from all 3,014 classified citations (upper bar, excluding 74 absent and 33 undetermined pairs) to the 495 substantive uses (lower bar), showing that containment is driven overwhelmingly by rebuilding proofs (88.5\%) rather than public corrections (0.6\%), revised editions (6.9\%), or unamended propagation (4.0\%). \textbf{C.} Chronological incidence matrix of all 438 instances of rebuilding proofs across 104 cited and 271 citing works (dashed line marks same-year citations), showing a sustained three-decade practice concentrated on foundational papers: the four most frequently rebuilt works (bars at right) account for nearly a quarter of all instances (99 of 438).}
  \label{fig:citation-overview}
\end{figure}

Rather than compiling isolated errata, we analyze each discrepancy along four dimensions: its primary mathematical cause, its impact on the original paper's main claim (intact, weakened, or refuted), whether it arises as a composition error when combining intermediate results, subroutines, or prior theorems, and how subsequent citing papers respond. In particular, we distinguish cases where later works inherit an unamended error from those where authors adopt a corrected edition, publish an external fix, or avoid propagation by rebuilding the required proofs within their own frameworks, that is, establishing the needed result anew, via an alternative construction, or from an independent third-party proof without inheriting the flawed step (Fig.~\ref{fig:citation-overview}).

Our analysis reveals a clear structural pattern in how mathematical errors behave across the literature. Isolated single-step slips rarely undermine a paper's core algorithmic idea or main claim, because local fixes typically restore the step without altering the stated hypotheses or conclusions. Serious failures instead concentrate in composition errors, which can propagate into later proofs, resource estimates, and software when prior results are reused directly. In practice, however, widespread propagation has been contained primarily because later authors rebuild the required proofs within their own frameworks rather than relying on printed statements unchanged.

Yet relying on ad hoc proof rebuilding has clear limits. Because rebuilding proofs case by case in natural language leaves published flaws unamended, reusing prior statements directly remains unreliable for both human researchers and AI agents. Moving from manual proof rebuilding to formalization in \Lean{} turns this necessary reconstruction into a machine-checked process that exposes hidden assumptions and contains error propagation. Anchoring formalized results in unified mathematical representations within a shared library such as Qatlib further enables verified quantum components to be reused directly across papers. Section~\ref{sec:results} traces how citing papers contain or propagate discrepancies, explains why composition errors break main claims, and presents illustrative counterexamples and repairs. Section~\ref{sec:discussion} examines implications for formal verification and shared libraries, Section~\ref{sec:methods} summarizes our methodology, and Appendices~\ref{app:taxonomy} to~\ref{app:counterexamples} provide full tables, edition comparisons, and explicit counterexamples.

\section{Results}
\label{sec:results}

\subsection[How citing papers contain error propagation]{How citing papers contain error propagation}
\label{sec:citation-containment}

To trace what happens to a mathematical discrepancy once a paper enters the literature, we examined how each citing paper actually uses the affected work. Rather than treating all paper-level citations alike, we distinguish general background mentions and restatements without proof reliance from substantive uses that incorporate the affected result into a new derivation, resource estimate, or software implementation. Within those substantive uses, later authors respond in one of four ways: propagating the unamended claim directly, adopting an author-revised edition, publishing an external correction, or avoiding propagation by rebuilding the required proof within their own framework (Fig.~\ref{fig:citation-overview}).

Applying this classification to all 3,014 classified citations to affected works (spanning 613 citing and 209 cited works) reveals a clear pattern of containment (Fig.~\ref{fig:citation-overview}B). Only 16.4\% of citations (495 pairs) substantively use the affected result, whereas the vast majority are general background mentions (82.1\%, 2,475 pairs) or restatements without proof reliance (1.5\%, 44 pairs). Within those 495 substantive uses, just 4.0\% (20 pairs, or 0.7\% of all classified citations) carry an unamended discrepancy forward. This containment is driven not by external public corrections in citing papers (0.6\%, 3 pairs) or direct adoption of revised editions (6.9\%, 34 pairs, as when \citet{Wiebe2011QuantumDynamics} apply the corrected operator-norm-to-trace-distance bound of \citet{Berry2007SparseHamiltonians}, see Appendix~\ref{app:trajectories}), but by the 88.5\% of substantive uses (438 pairs) in which later authors rebuild the needed proofs themselves. Because those proofs are rebuilt privately inside later papers, the original flawed statements remain unamended in the literature.

Placed against the broader citation network of 747 quantum algorithm works and 7,583 internal citations from 1991 to 2026, the scale of this containment stands out (Fig.~\ref{fig:citation-overview}A). Across all four algorithmic domains, direct propagation (20 pairs), external corrections (3 pairs), and uses of corrected editions (34 pairs) together account for only 57 trajectories, rare exceptions within a dense web of citations. By contrast, rebuilding proofs is a sustained, field-wide practice spanning 104 cited works and 271 citing works across three decades (Fig.~\ref{fig:citation-overview}C). The four most frequently rebuilt foundational works alone account for nearly a quarter of all 438 instances (99 pairs), showing that later generations repeatedly reconstruct core steps within their own notation rather than relying on printed proofs directly.

\subsection{Error propagation across citations}
\label{sec:trajectories}

\begin{figure}[p]
  \centering
  \includegraphics[width=0.98\textwidth,height=0.78\textheight,keepaspectratio]{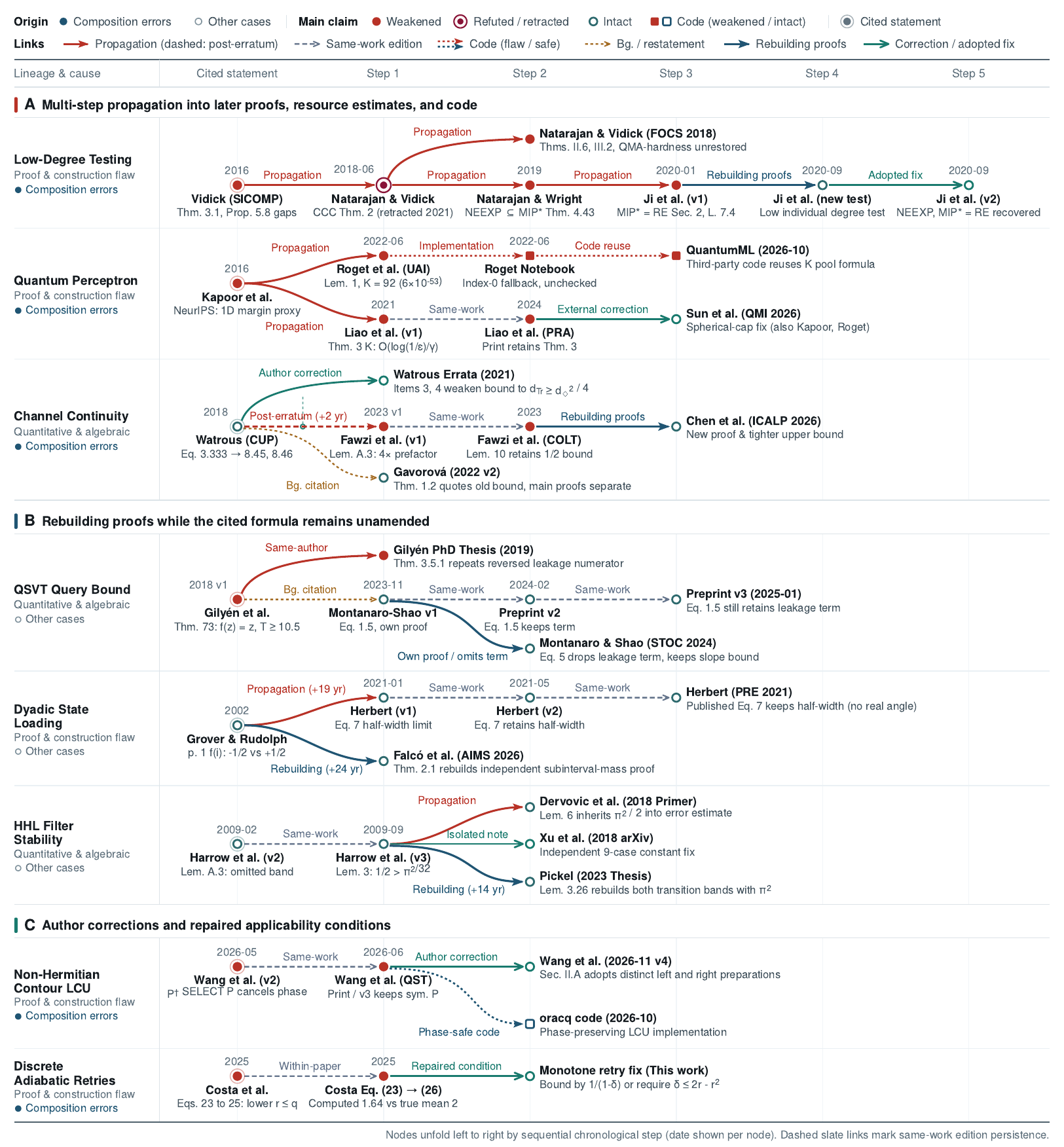}
  \caption{Representative citation trajectories showing how discrepancies propagate, persist despite private repairs, or converge under explicit fixes. \textbf{A.} Direct reuse carries hidden discrepancies across multiple papers and into software in low-degree testing, quantum perceptron learning, and channel continuity, even years after standalone errata, until a full proof reconstruction or multi-paper correction intervenes. \textbf{B.} In QSVT query lower bounds, dyadic state loading, and Harrow, Hassidim, and Lloyd (HHL) filter stability, later works protect their own results by rebuilding proofs while the original flawed formulas continue to resurface elsewhere. \textbf{C.} Non-Hermitian contour linear combination of unitaries (LCU) and discrete adiabatic solver retries illustrate how author revisions, phase-preserving implementations, and explicit validity conditions repair composition errors directly. Node styles indicate main-claim impact on the cited work (for instance, Watrous's monograph remains intact overall even as its errata weaken Eq.~(3.333), whereas Gily{\'e}n et al.'s extended Theorem~73 is weakened by its reversed leakage bound).}
  \label{fig:contagion-timeline}
\end{figure}

Although 96.0\% of substantive uses avoid propagating an unamended discrepancy, high overall containment does not render unamended claims harmless. Tracing representative citation lineages reveals three linked patterns (Fig.~\ref{fig:contagion-timeline}). First, whenever later authors treat a published theorem, table, or subroutine as a ready-made component without checking its underlying assumptions, a single hidden discrepancy can propagate across multiple papers and into open-source software (Fig.~\ref{fig:contagion-timeline}A). Second, standalone errata or isolated notes rarely stop this spread on their own, and halting an active chain typically requires rebuilding the underlying proof. Third, while private proof rebuilding and defensive coding protect individual new works, they leave the original flawed statements unamended to resurface years later in theses, primers, and preprints (Fig.~\ref{fig:contagion-timeline}B), until explicit repairs and validity conditions are published (Fig.~\ref{fig:contagion-timeline}C).

A decade-long lineage in fixed-pool quantum perceptron learning illustrates how an implicit dimensional assumption can spread from a theorem statement into open-source code (Fig.~\ref{fig:contagion-timeline}A). In 2016, \citet{Wiebe2016Perceptron} estimated the probability that a random Gaussian weight vector classifies all linearly separable points of margin $\gamma$ using a one-dimensional margin proxy independent of ambient dimension $D$, and used that rule to size the candidate pool. On orthogonal unit basis vectors, however, each training constraint halves weight space, causing the true joint feasibility to collapse exponentially with the number of training points (Appendix~\ref{app:counterexamples} and Fig.~\ref{fig:perceptron-collapse}). This dimension-free rule passed directly into \citet{Roget2022Perceptron} (2022), its companion notebook (which silently returns a default vector upon pool exhaustion without re-checking training signs) and third-party \code{QuantumML} code~\citep{RogetNotebook,QuantumMLPerceptron}, and subsequently into \citet{Liao2024Perceptron} (2024), where it turned a valid fixed-pool query bound into an unsupported margin scaling. At the 2022 benchmark dimensions, the rule misses the true pool hit probability by 52 orders of magnitude. Only a decade later did \citet{Sun2026Perceptron} (2026) publish a spherical-cap correction addressing all three prior works, while the underlying fixed-pool search bounds remain intact once the true joint feasibility is supplied explicitly.

Such dependency chains can also branch rapidly across foundational complexity results, where only a full proof reconstruction halts the spread (Fig.~\ref{fig:contagion-timeline}A, with locators in Table~\ref{tab:app-trajectories}). Local gaps in the 2016 low-degree test of \citet{Vidick2016LowDegree} entered the CCC 2018 paper of \citet{NatarajanVidick2018CCC} before its formal retraction in January 2021. Prior to retraction, reliance on the CCC 2018 test split into two branches: the FOCS 2018 quantum-games PCP paper of \citet{NatarajanVidick2018FOCS}, and the sequential chain from $\mathrm{NEEXP}\subseteq\mathrm{MIP}^*$~\citep{NatarajanWright2019} into version~1 of $\mathrm{MIP}^*=\mathrm{RE}$~\citep{Ji2020MIPEqualsRE}. In September 2020, \citet{Ji2020LowIndividualDegree} stopped the spread by rebuilding a new quantum soundness proof for the classical low individual degree test, recovering both $\mathrm{NEEXP}\subseteq\mathrm{MIP}^*$ and version~2 of $\mathrm{MIP}^*=\mathrm{RE}$. Even so, the CCC 2018 paper remains permanently retracted, and the FOCS 2018 QMA-hardness claim remains unrestored due to a separate amplification error~\citep{NatarajanNirkhe2024QPCP}.

Publishing a standalone erratum does not guarantee that later works will stop citing the original flawed statement (Fig.~\ref{fig:contagion-timeline}A). In June 2021, \citet{Watrous2021TQIErrata} posted an errata sheet halving the constant in the trace-to-diamond-distance inequality of his 2018 monograph~\citep{Watrous2018TQI}. Two years later, both the preprint and COLT 2023 versions of \citet{Fawzi2023Channel,Fawzi2023COLT} still invoked the original factor, underestimating their sufficient sample prefactor fourfold while preserving asymptotic scaling. Later, \citet{Chen2026ChannelICALP} avoided the bound with a new proof giving a tighter estimate, whereas \citet{Gavorova2022Postselection} cited the old inequality only as background and proved her main results independently. Unchecked reuse of numerical tables shows similar persistence: four swapped AES128 and AES192 gate-depth entries from \citet{Grassl2016GroverAES} (2016) carried directly into the comparison baselines of \citet{Jaques2020Eurocrypt} (2020), shifting those historical depth-width baselines by $+14.28\%$ and $-12.49\%$ while leaving the new circuits and improvement direction intact.

Conversely, when later authors rebuild key steps in their own frameworks or enforce defensive checks in software, propagation is blocked locally even as the original flawed statements persist in the literature (Fig.~\ref{fig:contagion-timeline}B). In QSVT, \citet{MontanaroShao2024} quoted the flawed leakage bound of \citet{Gilyen2019QSVT} (analyzed in Section~\ref{sec:prevalence-repairs}) in early preprints, yet proved their main degree bound independently via dual polynomials and dropped the flawed term in STOC 2024, even as the original formula had already been repeated in Gily{\'e}n's thesis~\citep{Gilyen2019Thesis}. In dyadic state loading, the 2002 interval-midpoint slip of \citet{GroverRudolph2002} resurfaced 19 years later in \citet{Herbert2021Preprint,Herbert2021PRE} (invalidating deeper-level rotations while leaving its first-level Theorem~1 intact), whereas \citet{Falco2026GroverRudolph} (2026) avoided it by rebuilding the proof from subinterval probability masses. For the Harrow, Hassidim, and Lloyd (HHL) algorithm, an omitted transition-band term in \citet{Harrow2009HHLv3} entered the primer of \citet{Dervovic2018QLSPrimer} two days after \citet{Xu2018HHLNote} posted a separate note pointing it out, before \citet{Pickel2023HHL} (2023) rebuilt the filter bound across both transition bands. At the software level, Qiskit~2.1.2 and Stim~1.15.0~\citep{Qiskit212Stabilizer,Stim115Tableau} both avoid the stabilizer-tableau row-overwrite bug in \citet{AaronsonGottesman2004} even though later expositions continued to repeat the original procedure~\citep{KociaHuangLove2017,UMDStabilizerNotes}. Additional trajectories are indexed in Appendix~\ref{app:trajectories}.

\subsection[Where composition errors arise and how they affect main claims]{Where composition errors arise and how they affect main claims}
\label{sec:discrepancies}

\begin{figure}[tbp]
  \centering
  \includegraphics[width=0.90\textwidth,height=0.56\textheight,keepaspectratio]{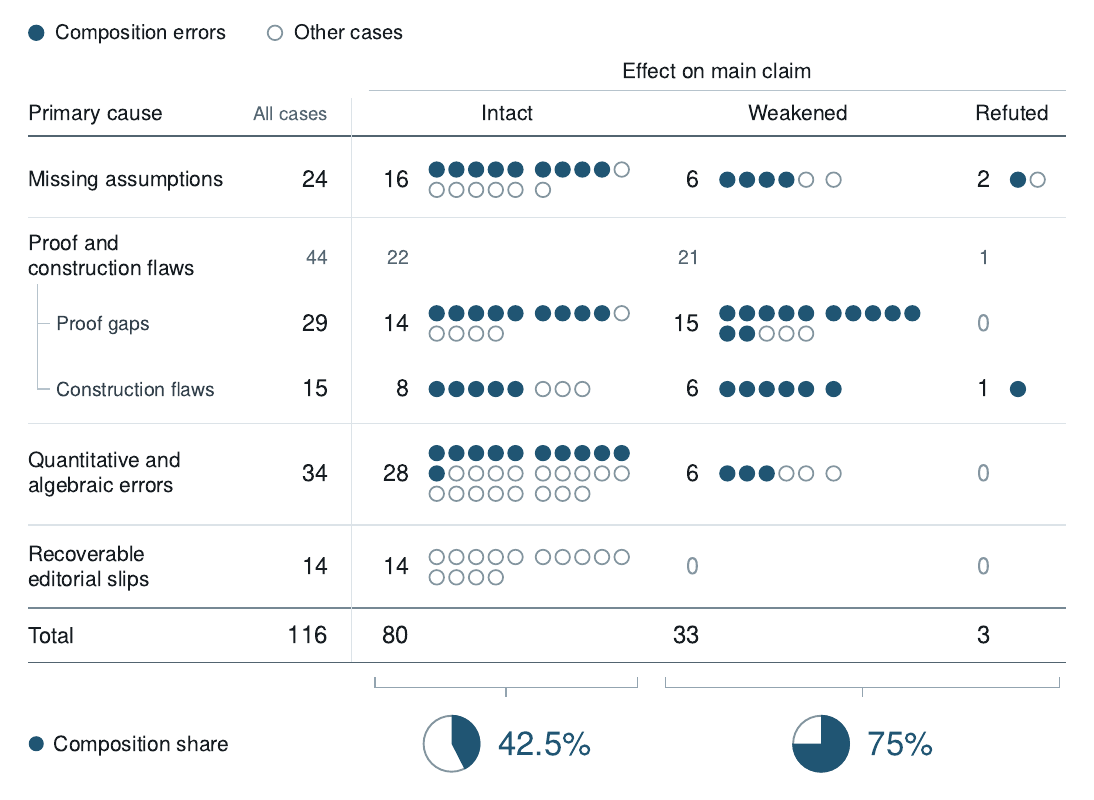}
  \caption{Distribution of composition errors across primary causes and main-claim impacts (116 distinct cases across 117 records). Filled dots denote composition errors (61 cases) arising when combining intermediate results, subroutines, or prior theorems, whereas open dots denote other cases (55 cases, comprising single-step errors and ambiguous-boundary cases). Composition errors concentrate heavily in proof and construction flaws (75\%) and missing assumptions (58\%), remain less common in quantitative and algebraic errors (41\%), and are completely absent from recoverable editorial slips (0\%, all leaving the main claim intact). Bottom charts highlight their disproportionate impact: composition errors account for 75\% of weakened or refuted main claims (27 of 36), compared with 42.5\% of intact claims (34 of 80).}
  \label{fig:errata-taxonomy}
\end{figure}

To examine how broadly composition drives published flaws, including which types of errors it generates and how severely it affects main claims, we classified 116 distinct discrepancies across our screened corpus (117 records, with full cross-tabulations and statistical tests in Appendix~\ref{app:taxonomy}). Each case pairs an exact locator with an explicit counterexample or short calculation (Fig.~\ref{fig:errata-taxonomy}).

Across primary mathematical causes and main-claim outcomes, most discrepancies turn out to be locally benign (Fig.~\ref{fig:errata-taxonomy}). More than two-thirds leave the original main claim intact after local repair (80 of 116), roughly a quarter weaken it through stricter hypotheses, looser bounds, or revised procedures (33), and only three refute it outright under its stated model. Even those three refutations, in the bounded-degree quantum approximate optimization algorithm (QAOA)~\citep{LinZhu2016QAOA}, independent-copy Gauss-sum estimation~\citep{vanDamSeroussi2002Gauss}, and norm-only quantum principal component analysis (QPCA) state preparation~\citep{Tang2021QPCA}, mark sharp model boundaries while leaving valid methods in the same works under broader access or nondegenerate models intact.

Separating \emph{composition errors} (discrepancies arising when combining or chaining intermediate results, subroutines, or prior theorems, either within one paper or across works) from single-step slips reveals where serious failures concentrate (Fig.~\ref{fig:errata-taxonomy}). Composition errors make up just over half of the collection (61 of 116, including 53 within-paper and 8 cross-paper cases), yet they are strongly skewed across error types: they dominate proof gaps, construction flaws, and missing assumptions, appear less often in algebraic slips, and never occur among recoverable editorial slips. More importantly, they account for three quarters of all weakened or refuted main claims (27 of 36, including every weakened or refuted construction flaw), whereas 95\% of clearly single-step cases leave the main claim intact. Even after excluding all editorial slips, or conservatively pooling ambiguous-boundary cases with single-step errors, composition errors remain far more likely to undermine a main claim (Appendix~\ref{app:taxonomy}). At the same time, slightly over half of composition errors still leave the main claim intact once the mismatched assumption is repaired locally.

This asymmetry reflects a simple structural mechanism. An isolated single-step slip is confined to one local calculation or printed formula where the surrounding setup and hypotheses already agree, so correcting the local detail restores the step without changing the algorithm or its stated guarantee. A composition error instead occurs at the boundary where one intermediate result, subroutine, or prior theorem is fed into another. Even when each piece is valid on its own, the guarantee delivered by the first step can fail to match the condition required by the next, whether in parameter domain, norm, complex phase, probability direction, or input access model. When that missing condition already holds in the wider setup or can be enforced without altering asymptotic scaling, the main claim survives. When it cannot, restoring validity requires a modified construction, stricter hypotheses, or a weaker quantitative bound.

\subsection[Illustrative counterexamples and repairs]{Illustrative counterexamples and repairs}
\label{sec:prevalence-repairs}

Three brief examples illustrate how concrete counterexamples expose both isolated slips and composition errors and point directly to explicit repairs (full derivations and numerical checks appear in Appendix~\ref{app:counterexamples} and Fig.~\ref{fig:contagion-timeline}B, C). First, as an isolated single-step error, the QSVT query lower bound in the extended STOC 2019 preprint of \citet{Gilyen2019QSVT} (repeated in Gily{\'e}n's thesis~\citep{Gilyen2019Thesis}) reverses the sign of the error shift inside a decreasing leakage function. Testing the bound on an exact one-query identity circuit shows that the printed expression exceeds the true query count and even diverges near the evaluation point. Reversing the shift signs and clamping the shifted endpoints to the valid domain removes the divergence while leaving the central slope bound intact (Fig.~\ref{fig:qsvt-divergence}).

Second, in contour-based non-Hermitian matrix simulation, \citet{Wang2026Contour} invoke the valid linear combination of unitaries (LCU) framework of \citet{Berry2017Sparse} to combine branches with complex weights. In both the preprint and the published journal article, however, placing those complex weights into a symmetric preparation template introduces a cross-paper composition error that cancels their phases. During formalization, our team constructed a minimal scalar counterexample showing that the circuit evaluates to zero instead of the intended target and shared it with the authors, who promptly revised preprint version~4 with separate left and right preparations (citing \Lean{} checks)~\citep{Wang2026ContourV4}, while our \code{oracq} library already retained complex weights in its phase-preserving implementation~\citep{Chen2026Oracq}.

Third, as a within-paper composition error in discrete adiabatic linear-system solving, \citet{Costa2025AdiabaticQLS} substitute a lower bound on the per-trial failure probability into an expression meant to upper-bound the expected number of independent restarts. A short numerical counterexample shows that the printed expression underestimates the true expected retry count. Replacing it with an upper bound on failure probability, or explicitly imposing the matching parameter condition, restores validity without altering the asymptotic scaling (Appendix~\ref{app:counterexamples}).

\section{Discussion}
\label{sec:discussion}

\paragraph{From ad hoc proof rebuilding to formalization.}
Our first main implication concerns how theoretical knowledge endures and self-corrects in practice. A quantum algorithm paper survives in the scientific record primarily through its core conceptual advance rather than the flawless execution of every intermediate step. Across the citation network we examined, public corrections in citing papers and adopted revisions remain rare (0.6\% and 6.9\% of substantive citing uses), whereas in 88.5\% of substantive citing uses (438 of 495) later authors absorbed the central idea and rebuilt the required proofs within their own frameworks rather than carrying printed formulas forward unchanged. In effect, the research community operates an uncoordinated, decentralized immune system that contains many published flaws before they corrupt later work. Yet this decentralized safeguard carries two structural limits. First, because ad hoc proof rebuilding takes place privately inside subsequent papers, the original flawed statements remain unamended in the published literature (Fig.~\ref{fig:contagion-timeline}B). Direct comparison of arXiv preprints against published versions of record across 87 works and 127 selected discrepancy points reinforces this persistence: 109 points (85.8\%) remained unamended in print (61 explicitly persisted and 48 appeared in unchanged passages), 11 (8.7\%) were partially modified, and only 7 (5.5\%) were fully repaired at publication (Appendix~\ref{app:taxonomy}). Second, although rebuilding arguments within one consistent framework blocks propagation, no single natural-language paper can reconstruct everything upward from basic definitions and textbook theorems, so every new study must still align and compose its setup with prior results.

Both limits make direct reuse of natural-language results unreliable for human researchers and AI agents alike whenever theorems, error bounds, or subroutines are treated as ready-made components and combined into larger constructions. Even when prior results are valid, hidden mismatches in assumptions at component interfaces, such as real versus complex weights, one-dimensional margins versus high-dimensional orthants, or lower versus upper failure bounds, generate composition errors that account for three quarters of all weakened or refuted main claims. When such flaws or other unamended statements remain in the published record and later works invoke them directly, they can fuel multi-paper propagation across proofs, resource estimates, and open-source software, as seen in the quantum perceptron and low-degree testing chains. As large language models and automated reasoning agents increasingly participate in literature synthesis, proof generation, and code implementation, relying directly on unverified natural-language claims magnifies this vulnerability across longer automated dependency chains. Moving from manual proof rebuilding to a proof assistant such as \Lean{} addresses this bottleneck by the same principle, turning necessary reconstruction into a rigorous, machine-checked process that extends one consistent framework to standard axioms without unproved domain assumptions, exposes implicit hypotheses before results are combined, and contains error propagation. AI agents pair naturally with \Lean{} because kernel checks prevent careless slips and force definitions, hypotheses, and bounds to match whenever results are combined.

\begin{figure}[tbp]
  \centering
  \includegraphics[width=0.94\textwidth,height=0.64\textheight,keepaspectratio]{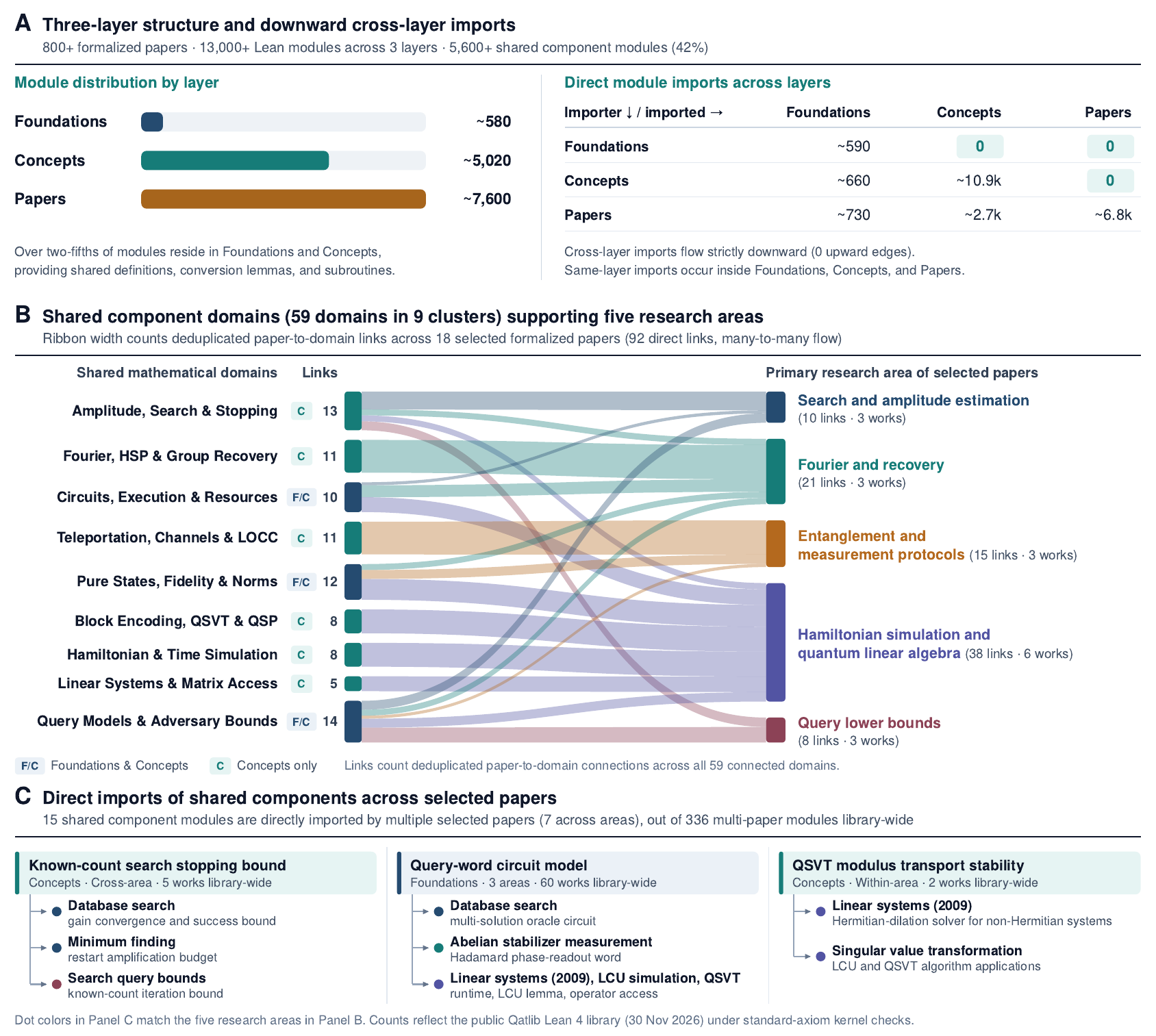}
  \caption{Shared formal architecture enabling direct cross-paper reuse in Qatlib. \textbf{A.} Over 13,000 \Lean{} modules across more than 800 formalized papers are organized into three layers with strictly downward cross-layer imports, keeping more than 5,600 reusable modules (42\%) in Foundations and Concepts as a stable shared base. \textbf{B.} Shared components generalize across subfields: 59 shared component domains grouped into nine clusters support five distinct research areas across 18 selected formalized papers (92 deduplicated paper-to-domain links). \textbf{C.} Concrete examples (from 336 multi-paper modules library-wide) show individual machine-checked components imported directly across multiple papers without re-proving prerequisites under standard-axiom \Lean{} kernel checks.}
  \label{fig:coverage-map}
\end{figure}

\paragraph{Shared formal libraries for direct cross-paper reuse.}
Our second main implication is that formalizing a derivation inside a standalone \Lean{} project is not yet enough for direct reuse across papers. When isolated repositories define their own foundational types, convention conversions, and repaired subroutines, formally verified results remain difficult to combine across studies, and rebuilding every prerequisite anew duplicates scholarly effort for human authors while multiplying token and compute costs for AI-assisted research. Anchoring formalized results in unified mathematical representations within a shared library such as Qatlib overcomes that isolation and turns individual proof checks into directly reusable community infrastructure (Fig.~\ref{fig:coverage-map}). Qatlib encompasses over 800 formalized papers and over 13,000 \Lean{} modules organized into three layers whose cross-layer imports flow strictly downward: Foundations (roughly 580 modules), Concepts (over 5,000), and Papers (roughly 7,600). Over 5,600 modules (42\%) reside in Foundations and Concepts as reusable components (Fig.~\ref{fig:coverage-map}A), encoding explicit validity hypotheses (state normalization, unitarity, complete positivity, and parameter domains), proved convention conversions (distinct left and right block-encoding preparations and distinct operator, trace, and diamond norms), and coupled accuracy-and-cost guarantees.

In practice, this layered architecture allows machine-checked and repaired components to be imported directly across multiple studies and subfields (Fig.~\ref{fig:coverage-map}B, C). For example, individual components, such as a known-count search stopping bound (five works library-wide), a query-word circuit model (60 works library-wide across multiple areas), and a QSVT modulus transport stability component (two works library-wide), are reused directly across papers without re-proving prerequisites. Early external adoption by the quantum-chemistry library \code{fqchem}, which imports Qatlib for a circuit-to-Hamiltonian reduction and its energy bounds~\citep{MatterLab2026FQChem}, further shows how machine-checked components transfer across independent libraries. Over time, maintaining repaired definitions, conversion lemmas, and subroutines in one checked framework provides a practical path to expand the small share (6.9\%) of substantive citations that currently adopt a published correction directly.

More broadly, Qatlib complements a rapidly maturing verification ecosystem spanning formally verified circuit optimizers and algorithm implementations~\citep{SQIR,VOQC,CoqShor}, quantum program logics~\citep{CoqQ,IsabelleQHL,QRHL,Qafny}, parallel \Lean{} libraries for quantum error correction, quantum information, quantum algorithms, and tensor networks~\citep{LeanQEC,LeanQIT,LeanQuantum,LeanQuantumAlg,TNLean}, language-model manuscript review~\citep{Jayaram2026PAT}, and \Lean{} literature-formalization frameworks~\citep{FormalPapers,ProofLoom,PaperFormalizer,She2026KAPPA,Bai2026Paper2Lean}. Alongside recent efforts that machine-check synthesized quantum programs against explicit specifications~\citep{Shirobokov2026QuantumPrograms} or axiomatize finite-dimensional quantum mechanics from physical postulates~\citep{Yin2026AxQMLib}, Qatlib occupies a distinct empirical and architectural niche: pairing large-scale citation-network analysis with a modular library of repaired algorithmic components. Where individual checks overlap with prior public sources, we credit them directly, including the 2004 author errata~\citep{NielsenChuang2004Errata}, \citet{Willsch2023Shor}, and \citet{Yin2026AxQMLib} for the modulo-21 Shor counterexample in \citet{NielsenChuang2000,NielsenChuang2010}, as well as overlapping formula checks reported by \citet{FormalPapers}.

\paragraph{Limitations and scope.}
Several limitations bound how our findings should be interpreted. First, all reported counts apply strictly to the examined corpus, citation set, and editions. We make no claims about field-wide error rates or generalization to other mathematical sciences, and many omitted conventions or local slips are already classified as leaving the main claim intact rather than invalidating the underlying idea. Second, while the \Lean{} kernel guarantees logical validity from stated formal hypotheses, it does not by itself guarantee \emph{statement faithfulness}, namely that a formal statement exactly captures the natural-language intent of the cited paper. Because our formalization and literature review relied extensively on AI-assisted workflows, misunderstandings or checking oversights on our part remain possible: a boundary counterexample may fall in an edge case the original authors considered benign or outside their intended regime, a flagged gap in a printed derivation may reflect a narrower intended statement than the literal wording conveys, and some details may have been overlooked. We take full responsibility for all reported conclusions and therefore pair every documented discrepancy with an exact edition locator and an explicit counterexample or short calculation so that readers and original authors can inspect the source directly and correct any misunderstanding.

\paragraph{Future directions.}
Looking ahead, these findings and limitations point to three concrete directions for future work. First, quantifying the human effort, compute, and token costs saved when researchers and AI agents import verified components from a shared library, rather than rebuilding prerequisites from scratch, will clarify the practical return on shared formal infrastructure. Second, directly addressing the statement-faithfulness limitation above, future studies should test whether machine-checked composition constraints across a unified library can automatically expose transcription drift when independently formalized results are linked together. Third, building on modular, verified specifications to guide agent-assisted algorithm design and theorem proving offers a promising path toward trustworthy automated discovery across longer dependency chains.

\section{Methods}
\label{sec:methods}

\subsection[Literature corpus and discrepancy classification]{Literature corpus and discrepancy classification}
\label{sec:methods-classification}

Our primary sources are scholarly publications, including journal and conference articles, preprints, monographs, theses, and public lecture notes, anchored to the exact examined edition and locator. Reference software is not audited independently and is included at a named release only when it demonstrably inherits or avoids a documented discrepancy.

The literature corpus draws from works cataloged in the Quantum Algorithm Zoo~\citep{QuantumAlgorithmZoo} alongside foundational and recent papers from major physics and computer science venues (corpus and case counts are reported in Section~\ref{sec:results} and Appendix~\ref{app:taxonomy}). Candidate discrepancies were checked against the cited texts through two independent AI-assisted verification passes. Before classification, formalization-scope differences, routine remarks, and candidates whose proofs held up on closer inspection were filtered out, retaining only cases backed by an exact edition locator and an explicit counterexample or short calculation. Discrepancies present only in superseded earlier editions were recorded as historical entries rather than current flaws.

Each retained case is classified along four orthogonal dimensions: three characterizing the discrepancy in the cited work (described here) and a fourth capturing how citing works respond (Section~\ref{sec:methods-citations}). First, \emph{primary mathematical cause} separates four categories: \emph{missing assumptions} (omitted or overly broad hypotheses, parameter ranges, normalization conditions, or access models), \emph{proof and construction flaws} (subdivided into \emph{proof gaps}, where the stated premises do not imply the step without proving the claim false, and \emph{construction flaws}, where following the stated procedure deviates from the intended object or operation), \emph{quantitative and algebraic errors} (incorrect constants, signs, monotonicity directions, table entries, or scaling bounds without a parallel correct expression in the same edition), and \emph{recoverable editorial slips} (restricted strictly to typos for which a parallel correct expression appears in the same edition, local substitution adds no hypothesis or proof step, and outputs and guarantees remain unchanged). Second, \emph{effect on the original main claim} is scored independently on three levels: \emph{intact} (local repair preserves the main theorem and asymptotic guarantee), \emph{weakened} (restoring validity requires stricter hypotheses, looser bounds, or a revised procedure), and \emph{refuted} (a model-level counterexample or information-theoretic lower bound rules out the claim within the stated restricted model, while noting any methods in the same work that remain valid under broader models). Third, \emph{error origin} traces the derivation upstream to distinguish \emph{composition errors} (introduced when combining or chaining intermediate results, subroutines, or valid prior theorems within one paper or across works, where the guarantee delivered by an earlier step fails to match the condition required by the next) from slips confined within a single step and \emph{ambiguous-boundary} cases where the derivation does not cleanly separate the two. This cleanly separates introducing a new mismatch when invoking a valid prior result from propagating an error already present in the cited paper. Archival data-file codes are mapped in the note to Table~\ref{tab:app-cause-effect}.

\subsection[Citation tracking, propagation taxonomy, and edition comparison]{Citation tracking, propagation taxonomy, and edition comparison}
\label{sec:methods-citations}

To evaluate how citing papers handle affected statements, we compiled a fixed set of directed citing-to-cited paper pairs from public citation indexes and corpus bibliographies, and obtained complete full texts (arXiv LaTeX sources or published/archived PDFs) to inspect the exact citation context of every pair. Bibliography edges point from citing works to cited targets, whereas trajectory figures orient arrows chronologically from cited papers to later work.

Citation classification followed a multi-stage AI-assisted verification protocol: an initial full-text reading pass across all pairs, a label-blind cross-check covering all initially flagged non-background citations, boundary candidates, and a stratified 10\% blind sample of background citations across the four topical domains, followed by direct verification against original PDF or TeX pages for every disagreement and candidate substantive use. After an ambiguous substantive citation surfaced in the blind background sample, we re-checked an additional batch of background citations to guard against missed substantive uses (full pair counts and exclusions appear in Table~\ref{tab:app-citation-breakdown}).

After excluding candidate pairs absent in the examined edition or lacking sufficient detail to determine mathematical reliance, each classified citation is separated into one of three top-level roles: \emph{general background citations} (broad mentions or valid invocations of unrelated results in the same paper), \emph{located restatements} (quoting the target statement without relying on it in a new derivation), or \emph{substantive uses} (actively incorporating the affected result into a new proof, resource estimate, or implementation). Within substantive uses, we classify citing-paper responses into four categories. First, \emph{propagation} covers cases where the flawed statement enters later proofs, resource estimates, or code, further distinguished by timing into \emph{unamended propagation} (before any public correction) and \emph{post-erratum propagation} (after an erratum had already appeared). Second, \emph{rebuilding proofs} covers cases where later authors establish the needed result without inheriting the flawed step (by deriving it anew, adopting an alternative proof route or construction, or relying on an independent third-party result) without publicly flagging the original flaw. Third, \emph{adoption of a corrected edition} covers cases where the citing work substantively relies on the corrected result from a revised edition. Fourth, \emph{external public correction} covers cases where a citing paper explicitly identifies and corrects the original discrepancy. Corrections issued by the original authors themselves (standalone errata sheets or revised editions) are tracked separately as \emph{author corrections} rather than folded into citing-paper counts. Finally, to examine whether discrepancies are repaired during peer review and publication, we performed a point-by-point comparison between arXiv preprints and published versions of record across works with both editions available (Table~\ref{tab:app-vor-comparison}).

\subsection[Formal verification in Lean 4 and verification boundaries]{Formal verification in Lean 4 and verification boundaries}
\label{sec:methods-lean}

All formal definitions, convention-conversion lemmas, counterexamples, and repaired subroutines in Qatlib are implemented in \Lean{} on Mathlib~\citep{Lean4,Mathlib}. Every compiled declaration in the public Qatlib release is checked across all direct and transitive proof dependencies so that only the three standard axioms of \Lean{} are admitted, namely propositional extensionality, classical choice, and quotient soundness, excluding unproved placeholders, ad hoc domain axioms, and unchecked computational reflection.

Because a proof kernel verifies only logical deduction from written formal hypotheses, checking whether a formalization faithfully reflects a cited paper requires aligning mathematical objects, dimensions, hypotheses, access models, error norms, and resource definitions directly against the cited edition. Routine omitted conventions and local slips that do not alter the core argument are grouped under cases leaving the main claim intact. How a discrepancy was first spotted, whether through formalization, short calculations, or AI-assisted search, is recorded separately from \Lean{} kernel checking, and we make no statistical claims about automated detection recall or efficiency. Given the scale of the corpus and our extensive use of AI-assisted workflows, misunderstandings of author intent, boundary interpretations, or oversights remain possible. As authors, we take responsibility for all reported conclusions and therefore provide exact edition locators and explicit counterexamples or calculations so that readers and original authors can inspect every case directly and help correct any mistake on our part.

\section*{Code and data availability}
The open-source Qatlib \Lean{} library~\citep{Qatlib}, its reusable components, core counterexamples (for the quantum perceptron, QSVT query lower bound, non-Hermitian contour LCU, and discrete adiabatic linear solver), and proof-checking scripts are publicly available at \url{https://github.com/quantum-atlas-ai/qatlib}. The companion dataset, containing all 117 discrepancy records (with exact edition locators, repaired validity conditions, and \Lean{} theorem references), the 3,121-pair citation table (3,014 classified citations), and the comparison of 127 selected discrepancy points between arXiv preprints and published editions, will be released publicly alongside Qatlib and is available from the corresponding author upon reasonable request.

\clearpage
\appendix
\numberwithin{equation}{section}
\numberwithin{figure}{section}
\numberwithin{table}{section}
\section[Discrepancy statistics and publication persistence]{Discrepancy statistics and publication persistence}
\label{app:taxonomy}

This appendix supplies the complete quantitative tables and edition checks backing the structural analysis in Section~\ref{sec:discrepancies} and the publication-persistence discussion in Section~\ref{sec:discussion}. It is organized into two parts. First, Tables~\ref{tab:app-cause-effect} and~\ref{tab:app-origin-breakdown} unpack the 116 distinct discrepancies (117 records) underlying Fig.~\ref{fig:errata-taxonomy}: Table~\ref{tab:app-cause-effect} maps where composition errors appear across primary mathematical causes, while Table~\ref{tab:app-origin-breakdown} and the accompanying Fisher exact tests quantify why composition errors undermine main claims far more often than single-step slips, followed by an external linear-ODE boundary example outside the 116-case corpus. Second, Table~\ref{tab:app-vor-comparison} tracks how rarely discrepancies present in arXiv preprints are repaired by the time papers appear in published versions of record.

\begin{table}[htbp]
\centering
\small
\caption{Primary mathematical causes, main-claim impacts, and composition-error shares across 116 distinct discrepancies.}
\label{tab:app-cause-effect}
\begin{tabular}{@{}lrrrrr@{}}
\toprule
& \multicolumn{3}{c}{Effect on main claim} & & \\
\cmidrule(lr){2-4}
Primary cause & Intact & Weakened & Refuted & Total & Composition errors \\
\midrule
Missing assumptions & 16 & 6 & 2 & 24 & 14/24 (58\%) \\
Proof and construction flaws & 22 & 21 & 1 & 44 & 33/44 (75\%) \\
\quad Proof gaps & 14 & 15 & 0 & 29 & 21/29 (72\%) \\
\quad Construction flaws & 8 & 6 & 1 & 15 & 12/15 (80\%) \\
Quantitative and algebraic errors & 28 & 6 & 0 & 34 & 14/34 (41\%) \\
Recoverable editorial slips & 14 & 0 & 0 & 14 & 0/14 (0\%) \\
\midrule
All distinct cases & 80 & 33 & 3 & 116 & 61/116 (53\%) \\
\bottomrule
\end{tabular}
\par\vspace{3pt}\footnotesize\raggedright
Note: Two archival records target the same 1996 preprint weakened proof-gap case of \citet{Boyer1996TightBounds} (whose 1998 published Section~8 distinguishes fixed and expected query budgets~\citep{Boyer1998TightBounds}), yielding 116 distinct cases across 117 records. In the companion data files, primary causes are coded as D (missing assumptions), G (proof gaps), I (construction flaws), F (quantitative and algebraic errors), and T (recoverable editorial slips), main-claim effects as B0 (intact), B1 (weakened), and B2 (refuted), and composition flags as X (cross-paper) and I (within-paper) versus N (single-step) and U (ambiguous boundary).
\end{table}

\begin{table}[htbp]
\centering
\small
\caption{Disproportionate impact of composition errors versus single-step slips on original main claims.}
\label{tab:app-origin-breakdown}
\begin{tabular}{@{}lrrrrr@{}}
\toprule
& & \multicolumn{3}{c}{Effect on main claim} & \\
\cmidrule(lr){3-5}
Origin category & Cases & Intact & Weakened & Refuted & Weakened or refuted \\
\midrule
Within-paper composition & 53 & 31 & 20 & 2 & 22/53 (41.5\%) \\
Cross-paper composition & 8 & 3 & 5 & 0 & 5/8 (62.5\%) \\
Composition errors (all) & 61 & 34 & 25 & 2 & 27/61 (44.3\%) \\
Other: confined within a single step & 37 & 35 & 2 & 0 & 2/37 (5.4\%) \\
\quad Excluding editorial slips & 23 & 21 & 2 & 0 & 2/23 (8.7\%) \\
Other: ambiguous boundary & 18 & 11 & 6 & 1 & 7/18 (38.9\%) \\
\midrule
All distinct cases & 116 & 80 & 33 & 3 & 36/116 (31.0\%) \\
\bottomrule
\end{tabular}
\end{table}

All 14 recoverable editorial slips are confined within a single step (0/61 versus 14/37, two-sided Fisher exact $p=1.87\times 10^{-7}$). Comparing composition errors against cases confined within a single step on weakened-or-refuted claims gives 27/61 (44.3\%) versus 2/37 (5.4\%, exploratory two-sided Fisher exact $p=2.49\times 10^{-5}$), remaining clear when excluding all 14 editorial slips (27/61 versus 2/23, $p=0.00194$) or conservatively pooling all 18 ambiguous-boundary cases into the non-composition group (27/61 versus 9/55, $p=0.00133$). The three model-level refutations comprise two composition errors (\citet{vanDamSeroussi2002Gauss} under construction flaws and \citet{Tang2021QPCA} under missing assumptions) and one ambiguous-boundary case (\citet{LinZhu2016QAOA} under missing assumptions).

As an external boundary comparison outside the 116-case corpus, we also verified a model-level counterexample to Theorem~1 of the first preprint of \citet{ChildsLiu2020SpectralODE} showing how time-dependent non-normality breaks instantaneous spectral bounds. On a rotating two-dimensional linear system whose instantaneous matrix $A(t)$ has constant eigenvalues $-1$ and $-2$, the co-rotating generator has eigenvalue $+1/2$, driving initial states separated by $O(e^{-T/2})$ to orthogonal normalized final states and forcing an $\Omega(e^{T/2})$ initial-state query lower bound under that preprint's premises. Chebyshev spectral discretization itself remains valid once stronger time-dependent stability conditions are imposed.

\begin{table}[htbp]
\centering
\small
\caption{Persistence of discrepancies from arXiv preprints to published editions.}
\label{tab:app-vor-comparison}
\begin{tabular}{@{}lrr@{}}
\toprule
Published edition status & All points (87 works) & 116-case subset (47 records) \\
\midrule
Fully repaired in published edition & 7 (5.5\%) & 7 (9.1\%) \\
Partially modified in published edition & 11 (8.7\%) & 9 (11.7\%) \\
Explicitly persisted in published edition & 61 (48.0\%) & 51 (66.2\%) \\
Passage identical to examined arXiv preprint & 48 (37.8\%) & 10 (13.0\%) \\
\midrule
Total checked points & 127 (100.0\%) & 77 (100.0\%) \\
\bottomrule
\end{tabular}
\par\vspace{3pt}\footnotesize\raggedright
Note: Covers 127 checked points across 87 works with both arXiv preprints and published versions of record. Several records span multiple equations or sub-claims checked individually, so 47 matched records from the 116-case collection yield 77 checked points, while the remaining 50 points come from other screened works with available published editions. Explicitly persisted counts audited flaws directly observed in the published text (including renumbered or edited passages), whereas Passage identical counts checked passages (including adjacent scope or premise checks) whose wording matches the examined arXiv preprint word for word.
\end{table}

Across the 127 checked points in Table~\ref{tab:app-vor-comparison}, 109 (85.8\%) either persisted explicitly or remained identical to the examined arXiv passage in the published version of record, while only 7 (5.5\%) were fully repaired at publication. Examples repaired upon publication include the missing $\cos\Delta t$ factor in Eq.~(1) of \citet{Lloyd2014QPCA} (restored on p.~631 of \textit{Nature Physics}, though a separate sample-copy budget issue remained) and Sections~7 and~8 of the 1998 published article of \citet{Boyer1998TightBounds} distinguishing fixed and expected query budgets. In targeted published-edition checks alongside this table, the four swapped AES depth entries in Table~5 of \citet{Grassl2016GroverAES}, the threshold and aliasing estimate in Section~4.2, Eq.~(4.8) of \citet{Berntson2025CompQSP}, and the symmetric LCU preparation in Section~2, Eqs.~(6) to~(9) of \citet{Wang2026Contour} all persisted in print (with the last repaired later in arXiv preprint version 4~\citep{Wang2026ContourV4}).

\section{Citation classification and representative trajectories}
\label{app:trajectories}

This appendix bridges the field-wide citation statistics in Section~\ref{sec:citation-containment} (Fig.~\ref{fig:citation-overview}) and the individual citation lineages discussed in Section~\ref{sec:trajectories} (Fig.~\ref{fig:contagion-timeline}). Table~\ref{tab:app-citation-breakdown} first lays out the full accounting from candidate citation pairs down to substantive citing-paper uses, showing how background citations, restatements, and rebuilding proofs separate from propagation and public corrections. To make the boundary between quoting a statement and substantively relying on it concrete, two contrasting anchors illustrate the distinction: \citet{Mosca2008Algorithms} (2008 preprint v1, Section~8.1, p.~44) restates the $[0,n^4/(2\epsilon)]$ time window and $(1-\epsilon)/(2n)$ guarantee of Theorem~5 of \citet{Childs2003WalkSTOC} without relying on it in a new proof, placing it outside the 495 substantive uses. By contrast, \citet{Wiebe2011QuantumDynamics} (preprint v2, p.~2, Eq.~(3)) directly apply the corrected operator-norm-to-trace-distance bound on p.~363 of \citet{Berry2007SparseHamiltonians} to bound output pure-state trace distance, placing it inside the 495 substantive uses. Moving from aggregate counts to specific lineages, Table~\ref{tab:app-trajectories} then indexes exact edition locators and outcomes for fifteen representative trajectories, covering all cases discussed in Section~\ref{sec:results} plus four additional cross-edition and lecture-note comparisons (projected entangled pair states (PEPS), commutator-scaled linear combination of Hamiltonian simulation (LCHS), Shor's factoring bound, and continuous-to-discrete quantum walks).

\begin{table}[htbp]
\centering
\footnotesize
\renewcommand{\arraystretch}{1.02}
\caption{How citing papers handle affected statements: from candidate citation pairs to substantive uses.}
\label{tab:app-citation-breakdown}
\begin{tabular}{@{}lrrr@{}}
\toprule
Citation category & Pairs & Share of classified & Share of substantive \\
\midrule
Excluded: absent in examined edition & 74 &  &  \\
Excluded: reliance undetermined from omitted details & 33 &  &  \\
\midrule
General background or unrelated valid result & 2,475 & 82.1\% &  \\
Located restatement without proof reliance & 44 & 1.5\% &  \\
Substantive citing-paper uses (subtotal) & 495 & 16.4\% & 100.0\% \\
\quad Rebuilding proofs & 438 & 14.5\% & 88.5\% \\
\quad Adoption of a corrected edition & 34 & 1.1\% & 6.9\% \\
\quad Propagation into proofs, estimates, or code & 20 & 0.7\% & 4.0\% \\
\quad External public correction in citing paper & 3 & 0.1\% & 0.6\% \\
\midrule
All classified citations & 3,014 & 100.0\% & 495 substantive \\
\bottomrule
\end{tabular}
\par\vspace{3pt}\footnotesize\raggedright
Note: Covers the fixed 3,121-pair citation set (620 citing works) and 3,014 classified citations (613 citing works).
\end{table}

\begin{table}[htbp]
\centering
\scriptsize
\setlength{\tabcolsep}{3pt}
\renewcommand{\arraystretch}{0.98}
\caption{Edition locators and outcomes for fifteen representative citation trajectories.}
\label{tab:app-trajectories}
\begin{tabularx}{\textwidth}{>{\raggedright\arraybackslash}p{2.25cm}>{\raggedright\arraybackslash}p{3.25cm}>{\raggedright\arraybackslash}p{5.15cm}>{\raggedright\arraybackslash}X}
\toprule
Lineage & Cited-paper locator & Citing papers, corrections, or code & Outcome and retained mechanism \\
\midrule
Quantum perceptron & NeurIPS 2016 Thms.~2, 3 (supp.\ p.~1)~\citep{Wiebe2016Perceptron} & UAI 2022 supp.\ Lemma~1, Thm.~4, code, PRA 2024 Thm.~3, QMI 2026 Sec.~3~\citep{Roget2022Perceptron,RogetNotebook,QuantumMLPerceptron,Liao2024Perceptron,Sun2026Perceptron} & Decade-long propagation into proofs and code, then separate-paper correction, fixed-pool bounds intact \\ \addlinespace[2.5pt]
Low-degree testing & Vidick 2016 Thm.~3.1, Prop.~5.8~\citep{Vidick2016LowDegree} & CCC 2018 (retracted 2021), FOCS 2018, Natarajan and Wright v3, $\mathrm{MIP}^*=\mathrm{RE}$ v1/v2, low individual degree test~\citep{NatarajanVidick2018CCC,NatarajanVidick2018FOCS,NatarajanWright2019,Ji2020MIPEqualsRE,Ji2020LowIndividualDegree,NatarajanNirkhe2024QPCP} & Multi-step error chain halted by rebuilding the proof, CCC retracted, FOCS QMA branch unrestored \\ \addlinespace[2.5pt]
Channel continuity & Monograph Thm.~3.56 Eq.~(3.333), Thms.~8.45, 8.46, 2021 errata items~3, 4~\citep{Watrous2018TQI,Watrous2021TQIErrata} & Fawzi et al.\ v2 Lemma~A.3 and COLT Lemma~10, Chen et al.\ ICALP 2026 Lemma~4, Gavorov{\'a} v2 Thm.~1.2~\citep{Fawzi2023Channel,Fawzi2023COLT,Chen2026ChannelICALP,Gavorova2022Postselection} & Post-erratum propagation ($4\times$ proof prefactor, $O(d/\epsilon^4)$ intact), Chen et al.\ give new tighter bound, Gavorov{\'a} independent \\ \addlinespace[2.5pt]
Grover-AES costing & PQCrypto 2016 Table~5, four swapped entries~\citep{Grassl2016GroverAES} & EUROCRYPT 2020 Table~10 depth-width baselines~\citep{Jaques2020Eurocrypt} & Propagation shifts AES128 ($+14.28\%$) and AES192 ($-12.49\%$) baselines, improvement direction intact \\ \addlinespace[2.5pt]
QSVT lower bound & Extended STOC 2019 Thm.~73 Eqs.~(68), (69)~\citep{Gilyen2019QSVT} & Gily{\'e}n thesis Thm.~3.5.1, Montanaro and Shao v1 to v3 Eq.~(1.5), STOC 2024 Eq.~(5), slope bound only~\citep{Gilyen2019Thesis,MontanaroShao2024} & Thesis repeats formula, Montanaro and Shao prove degree bound independently via dual polynomials \\ \addlinespace[2.5pt]
Contour LCU & QST 2026 Sec.~2 Eqs.~(6) to~(9)~\citep{Wang2026Contour} (citing \citet{Berry2017Sparse}) & Preprint v4 Sec.~II.A Eqs.~(6) to~(8), Oct.\ 2026 \code{oracq} code~\citep{Wang2026ContourV4,Chen2026Oracq} & Composition error in phase handling, author correction in v4 and complex-weight code control \\ \addlinespace[2.5pt]
Discrete adiabatic retries & Quantum 2025 Sec.~4 Eqs.~(23) to~(26)~\citep{Costa2025AdiabaticQLS} & Within-paper reuse of failure lower bound $r\le q$ in retry cost, monotone repair in this work & Composition error underestimates mean retries ($1.64$ vs.\ $2$), asymptotic scaling intact for fixed $\delta<1$ \\ \addlinespace[2.5pt]
HHL filter bound & Preprint v3 p.~9 Lemma~3~\citep{Harrow2009HHLv3} & Xu 2018 note, Dervovic v1 Lemma~6 Eqs.~(110) to~(114), Pickel 2023 proof~\citep{Xu2018HHLNote,Dervovic2018QLSPrimer,Pickel2023HHL} & Propagation into primer and rebuilt proof across both transition bands, $O(\kappa/t_0)$ intact \\ \addlinespace[2.5pt]
Dyadic loading & 2002 v1 p.~1 $f(i)$ half-width slip~\citep{GroverRudolph2002} & Herbert v1/v2 and PRE 063302-2 Eqs.~(5) to~(7), Fig.~1(b), Falc{\'o} et al.\ Thm.~2.1~\citep{Herbert2021Preprint,Herbert2021PRE,Falco2026GroverRudolph} & Propagation into deeper-level rotations (Thm.~1 uses Eq.~(9)) alongside rebuilt proof, binary-tree scheme intact \\ \addlinespace[2.5pt]
PEPS expectations & 2004 v1 Eq.~(3) index transpose~\citep{VerstraeteCirac2004PEPS} & 2008 review Sec.~7.2 p.~194, Fig.~19 pp.~195 to~196~\citep{VerstraeteMurgCirac2008} & Propagation flips Pauli $Y$ expectation ($+1\to -1$), variational PEPS ansatz intact \\ \addlinespace[2.5pt]
Commutator LCHS & 2026 v1 Prop.~4.14 Eq.~(4.73), Cor.~4.18 Eq.~(4.125)~\citep{Aftab2026CommutLCHS} & Author dissertation Prop.~4.5.13, Cors.~4.5.14, 4.5.17, App.~B.8~\citep{Aftab2026Thesis} & Persists into thesis, LCHS decomposition intact after discrete-tail and origin repair \\ \addlinespace[2.5pt]
Sparse simulation & 2007 journal edition p.~363~\citep{Berry2007SparseHamiltonians} & Wiebe et al.\ 2011 Eq.~(3) (preprint v2 p.~2)~\citep{Wiebe2011QuantumDynamics} & Substantive adoption of author-corrected operator-norm-to-trace-distance bound \\ \addlinespace[2.5pt]
Stabilizer tableau & 2004 Sec.~III Case~I~\citep{AaronsonGottesman2004} & Entropy 2017 Eq.~(37) and UMD notes copy, Qiskit 2.1.2 and Stim 1.15.0 avoid~\citep{KociaHuangLove2017,UMDStabilizerNotes,Qiskit212Stabilizer,Stim115Tableau} & Background repetition in expositions paired with software controls preventing row overwrite \\ \addlinespace[2.5pt]
Shor factor bound & 2000 and 2010 eds.\ Thms.~5.3, A4.13 ($1-2^{-m}$)~\citep{NielsenChuang2000,NielsenChuang2010} & 2004 errata ($1-2^{1-m}$), Willsch et al.\ and Yin et al.\ $N=21$ ($m=2$), Imperial and CTU notes~\citep{NielsenChuang2004Errata,Willsch2023Shor,Yin2026AxQMLib,EdalatQCLecture,CTUB0M36QUA2024} & Prior author erratum and literature $N=21$ counterexample, old bound quoted in lecture notes \\ \addlinespace[2.5pt]
Quantum walk map & 2008 v3 Sec.~V Eq.~(27)~\citep{Childs2008Walk} & April 2025 lecture notes p.~140 Eq.~(28.4)~\citep{Childs2025Notes} & Same-author persistence ($H=\operatorname{diag}(-1,0)$ flips sign), holds after scalar shift \\
\bottomrule
\end{tabularx}
\end{table}

\FloatBarrier
\section[Selected counterexamples, case studies, and repair conditions]{Selected counterexamples, case studies, and repair conditions}
\label{app:counterexamples}

Whereas Section~\ref{sec:results} focuses on cross-paper timelines and structural patterns without crowding the main narrative with equations, this appendix provides self-contained natural-language evidence for the concrete trajectories and illustrative repairs discussed in Sections~\ref{sec:trajectories} and~\ref{sec:prevalence-repairs}. Every derivation is written in the cited paper's own notation so that human readers and automated agents alike can inspect each discrepancy and its repair condition directly without running \Lean{}.

\begin{figure}[tbp]
  \centering
  \includegraphics[width=0.86\textwidth,height=0.36\textheight,keepaspectratio]{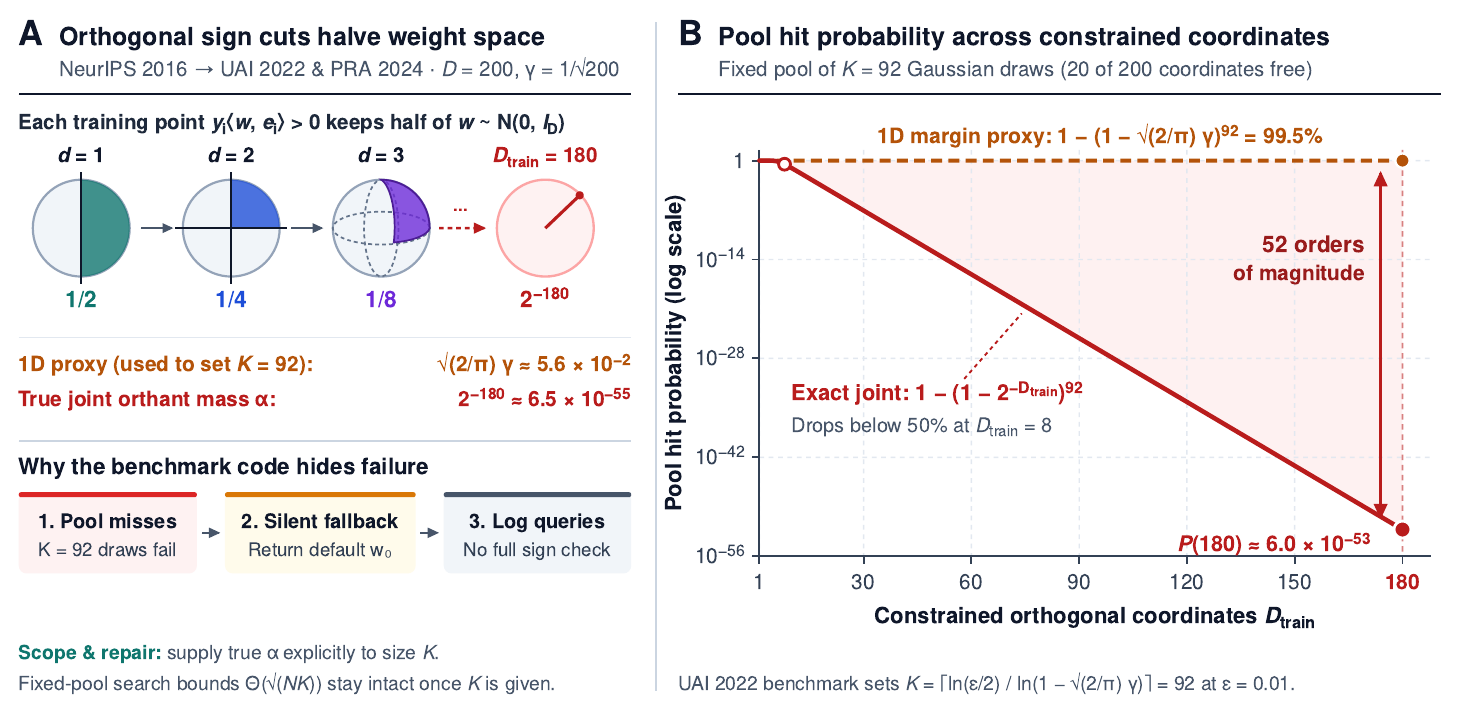}
  \caption{High-dimensional feasibility collapse and silent fallback in fixed-pool quantum perceptron learning~\citep{Wiebe2016Perceptron,Roget2022Perceptron,Liao2024Perceptron,Sun2026Perceptron}. \textbf{A.} On orthogonal unit basis vectors in $\mathbb{R}^{200}$ ($\gamma=1/\sqrt{200}$), each training sign constraint halves weight space, shrinking exact joint feasibility to $\alpha=2^{-180}\approx 6.5\times 10^{-55}$, far below the one-dimensional proxy $\sqrt{2/\pi}\,\gamma\approx 5.6\times 10^{-2}$, while the benchmark code hides pool exhaustion by silently returning a default vector $w_0$ without re-checking training signs. \textbf{B.} With pool size $K=92$ ($\epsilon=0.01$), true hit probability falls below 50\% by $D_{\mathrm{train}}=8$ and reaches $P(180)\approx 6.0\times 10^{-53}$, diverging by 52 orders of magnitude from the 99.5\% proxy curve.}
  \label{fig:perceptron-collapse}
\end{figure}

\begin{figure}[htbp]
  \centering
  \includegraphics[width=0.86\textwidth,height=0.36\textheight,keepaspectratio]{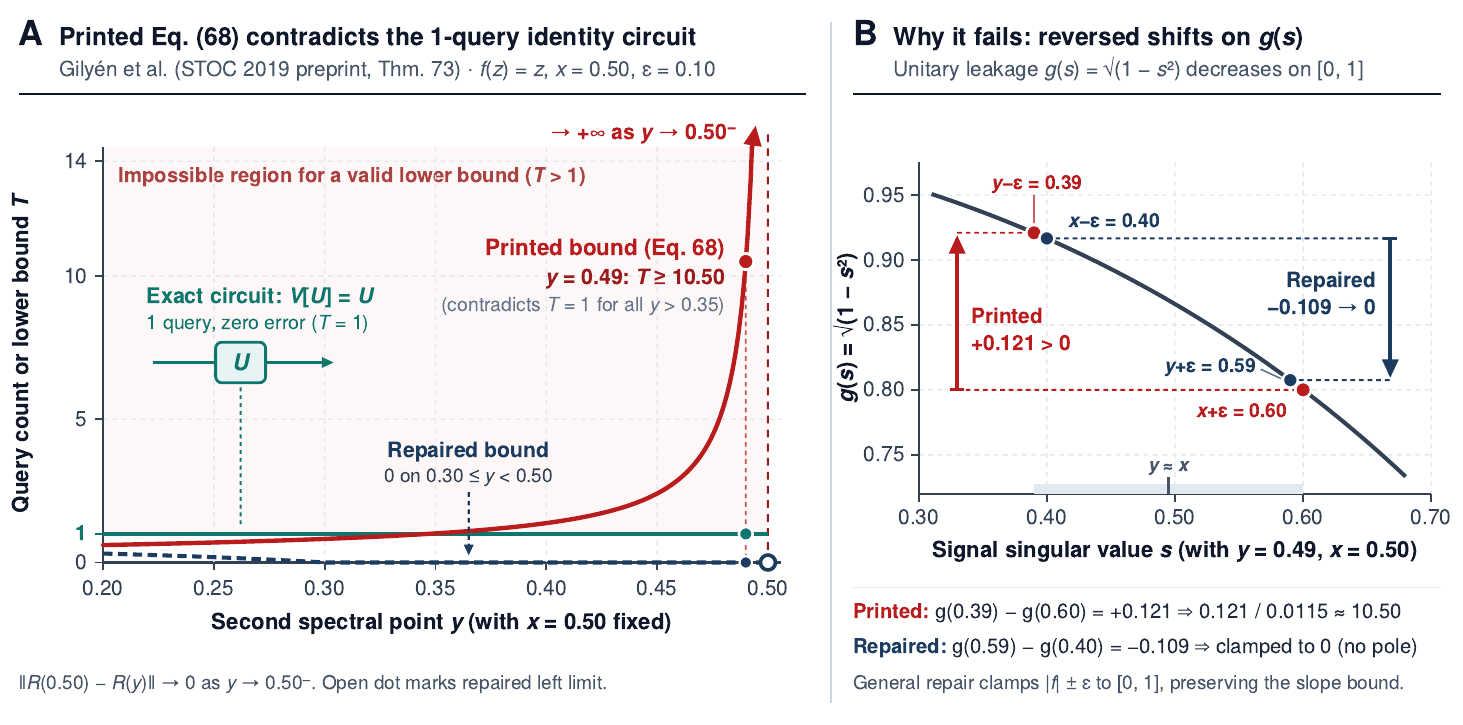}
  \caption{Divergence and domain-clamped repair of the QSVT leakage query lower bound in Theorem~73 (Eq.~(68)) of the extended STOC 2019 preprint of \citet{Gilyen2019QSVT}. \textbf{A.} For the exact one-query identity circuit $V[U]=U$ ($f(z)=z$, $T=1$) at $x=0.50$ and $\epsilon=0.10$, the printed bound contradicts $T=1$ for all $y>0.35$, demands $T\ge 10.50$ at $y=0.49$, and diverges as $y\to 0.50^-$, whereas the repaired bound eliminates the pole. \textbf{B.} Because $g(s)=\sqrt{1-s^2}$ decreases on $[0,1]$, reversing both $\epsilon$ shifts flips the leakage numerator from $-0.109$ to $+0.121>0$. Reversing the shifts and clamping the endpoints around $|f|$ to $[0,1]$ restores $0$ on the plateau while preserving the central slope bound.}
  \label{fig:qsvt-divergence}
\end{figure}

Table~\ref{tab:app-counterexamples} first summarizes seven representative case studies spanning the full spectrum of our taxonomy, from cross-paper and within-paper composition errors (quantum perceptron, non-Hermitian contour LCU, discrete adiabatic retries, and commutator-scaled LCHS) to isolated single-step or local analytic slips (QSVT leakage bound, HHL filter stability, and weighted QAOA derivatives). To make the contrast visually concrete, we open with two detailed illustrated case studies: the quantum perceptron (Fig.~\ref{fig:perceptron-collapse}) illustrates how a high-dimensional composition mismatch collapses true hit probability by 52 orders of magnitude while remaining hidden behind a silent code fallback, whereas the QSVT query lower bound (Fig.~\ref{fig:qsvt-divergence}) illustrates how a single-step sign reversal causes a local bound to diverge and how clamping the domain cleanly removes the pole. Five concise derivations then document the remaining cases in Table~\ref{tab:app-counterexamples}.

\begin{table}[htbp]
\centering
\scriptsize
\setlength{\tabcolsep}{3pt}
\renewcommand{\arraystretch}{0.96}
\caption{Seven representative case studies: cited discrepancies, natural-language counterexamples, and repair conditions.}
\label{tab:app-counterexamples}
\begin{tabularx}{\textwidth}{>{\raggedright\arraybackslash}p{2.9cm}>{\raggedright\arraybackslash}p{3.1cm}>{\raggedright\arraybackslash}p{4.3cm}>{\raggedright\arraybackslash}X}
\toprule
Case & Discrepancy in cited paper & Counterexample or short calculation & Repair condition and retained claim \\
\midrule
Quantum perceptron (Fig.~\ref{fig:perceptron-collapse})~\citep{Wiebe2016Perceptron,Roget2022Perceptron,Liao2024Perceptron} & One-dimensional Gaussian proxy for joint feasibility & $D=200$, $D_{\mathrm{train}}=180$, $K=92$ gives exact pool hit probability $\approx 6.003\times 10^{-53}$ & Supply exact joint probability $\alpha$ explicitly, fixed-pool search bounds remain intact \\ \addlinespace[2.5pt]
QSVT leakage bound (Fig.~\ref{fig:qsvt-divergence})~\citep{Gilyen2019QSVT} & Reversed $\epsilon$ signs inside decreasing radical $g(s)$ & $f(z)=z$, $x=0.50$, $y=0.49$, $\epsilon=0.10$ gives $T\ge 10.497$ vs.\ exact $T=1$ & Reverse $\epsilon$ signs and clamp $|f|\pm\epsilon$ to $[0,1]$, central slope bound intact \\ \addlinespace[2.5pt]
Non-Hermitian contour LCU~\citep{Wang2026Contour,Wang2026ContourV4} & Symmetric preparation $P^\dagger\operatorname{SELECT}P$ cancels complex phases & $A=U_A=i$, $\alpha_A=1$, $s=1$, $a_0=0$ gives inner block $0$ vs.\ target $1/\sqrt{2}$ & Use distinct left and right preparations ($\overline{l_j}r_j$, outer scales $b_k$, adopted in v4) \\ \addlinespace[2.5pt]
HHL filter stability~\citep{Harrow2009HHLv3,Xu2018HHLNote,Pickel2023HHL} & Omitted transition branch and understated constant & $\kappa=4$, $\lambda=1/4$, $\widetilde{\lambda}=1/8$ gives filter difference $1/2 > \pi^2/32\approx 0.3084$ & Replace $\pi^2/2$ by $\pi^2$ (Pickel) or $\pi^4/2+\pi^2$ (Xu), $O(\kappa/t_0)$ scaling intact \\ \addlinespace[2.5pt]
Commutator LCHS~\citep{Aftab2026CommutLCHS} & Continuous tail in Eq.~(4.73), omitted $\nu=0$ in Eq.~(4.125) & $H=0,L=1,R=h^2,\lceil R/h\rceil=1$, and $a=3,b=d=T=h=1,\eta=2c,\beta=1/(4c)$ & Bound discrete positive tail in Eq.~(4.73), retain $\nu=0$ origin or restrict $\nu>0$ \\ \addlinespace[2.5pt]
Adiabatic solver retries~\citep{Costa2025AdiabaticQLS} & Failure lower bound $r$ in unnormalized sum $1/(1-r)^2$ & $\delta=0.50,\epsilon_f=0.75,\ell=0$ gives expected trials $1/(1-q)=2 > 1.6384$ & Upper-bound by $1/(1-\delta)$ (or $(1-\delta)^{-2}$), or require $\delta\le 2r-r^2$ \\ \addlinespace[2.5pt]
Weighted QAOA derivative~\citep{Shaydulin2024WeightedQAOA} & Missing $\gamma$ inside differentiated trigonometric arguments & Four-cycle $(0.01,10^{-4},10^{-4},10^{-4})$ at $\beta=\pi/8,\gamma=2$ gives partial derivative $0.5200 > 0.5151$ & Restrict Lemma~2.1 domain to $0\le\gamma\le 1$ \\
\bottomrule
\end{tabularx}
\end{table}

\paragraph{Quantum perceptron candidate-pool sizing.}
Following Theorem~2 of \citet{Wiebe2016Perceptron} (proved on p.~1 of its official NeurIPS 2016 supplementary material), the supplementary proof of Theorem~4 in \citet{Roget2022Perceptron} sets the Gaussian candidate pool size at pool-failure tolerance $\epsilon$ from a one-dimensional margin proxy as $K = \lceil \ln(\epsilon/2) / \ln(1 - \sqrt{2/\pi}\,\gamma) \rceil$. On $D$ orthogonal unit basis vectors $\phi_i=e_i\in\mathbb{R}^D$ with sign labels $y_i\in\{-1,1\}$, the full-dataset maximum unit margin is $\gamma=1/\sqrt{D}$, whereas classifying all $D_{\mathrm{train}}\le D$ training points simultaneously requires $y_i\langle w,e_i\rangle>0$ on every constrained coordinate, giving exact joint probability
\begin{equation}
  \alpha = \Pr_{w\sim\mathcal{N}(0,I_D)}\bigl[\forall i,\, y_i\langle w,\phi_i\rangle > 0\bigr] = 2^{-D_{\mathrm{train}}}.
  \label{eq:app-perceptron-orthant}
\end{equation}
For this orthogonal construction at the UAI 2022 benchmark dimensions ($D=200$, $D_{\mathrm{train}}=180$, $\gamma=1/\sqrt{200}\approx 0.0707$, and $\epsilon=0.01$), the inherited formula sets $K=92$, yielding true hit probability $P_{\mathrm{pool}}=1-(1-2^{-180})^{92}\approx 92\times 2^{-180}\approx 6.003\times 10^{-53}$ (Fig.~\ref{fig:perceptron-collapse}). Upon pool exhaustion, the companion notebook silently retains the default index-0 candidate and logs queries without re-checking all training signs. Supplying $\alpha$ explicitly repairs pool sizing while keeping both fixed-pool search bounds intact: $O(\sqrt{K}\log(1/\epsilon'))$ marking calls of $O(N)$ data queries over $N$ training points at search failure tolerance $\epsilon'$ in \citet{Wiebe2016Perceptron}, and $\Theta(\sqrt{NK})$ queries in \citet{Liao2024Perceptron}.

\paragraph{QSVT leakage query lower bound.}
In Theorem~73 (Eqs.~(68) and~(69)) of the extended STOC 2019 preprint of \citet{Gilyen2019QSVT}, assuming an exact unit-scale block encoding of an unknown Hermitian matrix with spectrum in $I\subseteq[-1,1]$ and an $\epsilon$-accurate block encoding of $f(H)$, the printed query lower bound divides
\begin{equation}
  N_{\mathrm{printed}}(x,y) = \max\!\left\{ f(x) - f(y) - 2\epsilon,\quad \sqrt{1 - (f(y) - \epsilon)^2} - \sqrt{1 - (f(x) + \epsilon)^2} \right\}
  \label{eq:app-qsvt-printed}
\end{equation}
by the two-point reflection distance $\|R(x)-R(y)\| = \sqrt{(x-y)^2 + (g(x)-g(y))^2}$ in Eq.~(68), where $g(s)=\sqrt{1-s^2}$ and $R(z)$ is the two-dimensional reflection with entries $R_{11}=-R_{22}=z$ and $R_{12}=R_{21}=g(z)$ (and by $\sqrt{2}\max(|x-y|,|g(x)-g(y)|)$ in Eq.~(69), quoted as Eq.~(1.5) in preprints v1 to v3 of \citet{MontanaroShao2024}). Because $g(s)$ decreases strictly on $[0,1]$, translating signal-block bounds to the orthogonal leakage block requires reversing both $\epsilon$ signs. For $f(z)=z$ on $[0,1]$, the exact one-query circuit $V[U]=U$ achieves zero error ($T=1$). Yet at $x=0.50$, $y=0.49$, and $\epsilon=0.10$, Eq.~\eqref{eq:app-qsvt-printed} gives $N_{\mathrm{printed}}\approx 0.1208$ over $\|R(0.50)-R(0.49)\|\approx 0.01151$, yielding $T\ge 10.497$ (or $8.543$ under Eq.~(69)) and diverging as $y\to 0.50^-$ (Fig.~\ref{fig:qsvt-divergence}A). Reversing both $\epsilon$ signs and clamping the shifted endpoints around $|f|$ to $[0,1]$ yields the repaired leakage numerator
\begin{equation}
  \Delta_{\mathrm{safe}}(x,y) = \sqrt{1 - \min(1,|f(y)|+\epsilon)^2} - \sqrt{1 - \max(0,|f(x)|-\epsilon)^2}.
  \label{eq:app-qsvt-safe}
\end{equation}
Substituting $\Delta_{\mathrm{safe}}(x,y)$ for the reversed leakage term in Eq.~\eqref{eq:app-qsvt-printed}, clamping the numerator below at $0$, and dividing by $\|R(x)-R(y)\|$ yields $\max\{0, f(x)-f(y)-2\epsilon, \Delta_{\mathrm{safe}}(x,y)\}/\|R(x)-R(y)\|$. On the plotted range $0.20\le y<0.50$ at $f(z)=z$, $x=0.50$, and $\epsilon=0.10$, this reduces to $(0.30-y)/\|R(0.50)-R(y)\|$ for $0.20\le y<0.30$ and $0$ for $0.30\le y<0.50$, eliminating the pole while preserving the central slope bound (Fig.~\ref{fig:qsvt-divergence}B).

\paragraph{Non-Hermitian contour LCU.}
In Section~2 (Eqs.~(6) to~(9)) of \citet{Wang2026Contour}, reusing one complex preparation unitary $P$ in the symmetric template $P^\dagger\operatorname{SELECT}P$ compresses to $(\langle 0|\otimes I)(P^\dagger\otimes I)\operatorname{SELECT}(P\otimes I)(|0\rangle\otimes I) = \sum_j |p_j|^2 U_j$ (where $p_j=\langle j|P|0\rangle$), multiplying each selected branch by $|p_j|^2$ instead of its signed or complex weight. For the inner Hermitian-part combination $M_1=((1-i)A+(1+i)A^\dagger)/2$ normalized by $\alpha_1=\alpha_A\sqrt{1+s^2}$, taking exact scalar input $A=U_A=i$, $\alpha_A=1$, $s=1$, and $a_0=0$ gives target inner block $M_1/\alpha_1=1/\sqrt{2}$, whereas the printed symmetric circuit assigns weight $1/2$ to each branch and evaluates to $(i-i)/2=0$. The outer contour sum likewise replaces complex quadrature weights $w_k$ with $|w_k|$. Preprint version 4 separates left and right preparations at both layers, restoring bilinear weights $\overline{l_j}r_j$ and outer block scales $b_k>0$ with $\alpha_{\mathrm{out}}=\sum_k |w_k| b_k$~\citep{Wang2026ContourV4}.

\paragraph{HHL filter stability.}
Appendix~A, Lemma~3 of \citet{Harrow2009HHLv3} states the pointwise filter bound $|f(\lambda)-f(\widetilde{\lambda})|^2 + |g(\lambda)-g(\widetilde{\lambda})|^2 \le c\,\kappa^2(\lambda-\widetilde{\lambda})^2(f(\lambda)^2+g(\lambda)^2)$ with printed constant $c=\pi^2/2$, where $f(\lambda)=1/(2\kappa\lambda)$ and $g(\lambda)=0$ for $\lambda\ge 1/\kappa$, while $f(\widetilde{\lambda})=0$ and $g(\widetilde{\lambda})=1/2$ for $\widetilde{\lambda}\le 1/(2\kappa)$. Evaluating at $\kappa=4$, $\lambda=1/4$, and $\widetilde{\lambda}=1/8$ gives $(f(\lambda),g(\lambda))=(1/2,0)$ and $(f(\widetilde{\lambda}),g(\widetilde{\lambda}))=(0,1/2)$, so the left-hand side is $(1/2)^2+(1/2)^2=1/2$, exceeding $(\pi^2/2)\cdot 16\cdot(1/8)^2\cdot(1/4)=\pi^2/32\approx 0.3084$ because a transition-band cross-term is omitted. Replacing the constant $\pi^2/2$ with $\pi^2$ (rebuilt across both transition bands in \citet{Pickel2023HHL}) or $\pi^4/2+\pi^2$ (proved in the appendix of \citet{Xu2018HHLNote}) restores the inequality while preserving $O(\kappa/t_0)$ scaling.

\paragraph{Commutator-scaled LCHS.}
In \citet{Aftab2026CommutLCHS}, Proposition~4.14, Eq.~(4.73) bounds the positive discrete lattice tail $h\sum_{|jh|>R}|c(jh)|$ by the oscillatory continuous operator tail $\|\int_{|k|>R} c(k)e^{-iT(H+kL)}\,dk\|$, which fails on the scalar instance $H=0$, $L=1$, $R=h^2$, $0<h<1$, and $\lceil R/h\rceil=1$ (where Fourier cancellation makes the continuous integral strictly smaller than the first omitted positive lattice term), repaired by bounding the discrete positive tail directly. Separately, Corollary~4.18, Eq.~(4.125) omits the origin sample at $\nu=0$, where the omitted $\nu=0$ term contributes $2c$ times the kernel scale at $a=3$, $b=d=T=h=1$, $\sinh$ scale $\eta=2c$, and strip half-width $\beta=1/(4c)$ (for $c\ge 1$), growing without a uniform constant bound. Retaining the origin term or restricting to $\nu>0$ repairs the bound (independently of earlier standard-LCHS domain updates and multi-product commutator analyses~\citep{An2023LCHS,Mizuta2026MPF}).

\paragraph{Discrete adiabatic linear-system retries.}
In Section~4 (Eqs.~(23) to~(26)) of \citet{Costa2025AdiabaticQLS}, with target-failure probability $\delta$ and erroneous-branch conditional acceptance probability $\ell\in[0,\epsilon_f^2]$, actual per-trial failure probability is $q=\delta(1-\ell)\ge r=\delta(1-\epsilon_f^2)$. Independent restarts require expected trials $1/(1-q)$, whereas Eq.~(23) (reused in Eq.~(26)) writes $1/(1-r)^2$. At $\delta=0.50$, $\epsilon_f=0.75$, and $\ell=0$ ($q=0.50$, $r=0.21875$), the true mean $2$ exceeds $(1-r)^{-2}\approx 1.6384$. Bounding directly by $1/(1-\delta)$ (or $(1-\delta)^{-2}$ matching the squared form in Eq.~(23)), or adding $\delta\le 2r-r^2$, repairs the bound without altering asymptotic scaling for fixed $\delta<1$.

\paragraph{Weighted QAOA derivative bound.}
Lemma~2.1 (Eq.~(29)) of \citet{Shaydulin2024WeightedQAOA} states for $p=1$ weighted MaxCut on triangle-free graphs at $\beta=\pi/8$ that $|\partial\langle C(\gamma)\rangle/\partial w_{ij}| \le \frac{1}{2} + \frac{1}{2}(1+\gamma)|w_{ij}| + \frac{1}{4}\gamma\bigl(\sum_{v\in N(i)\setminus\{j\}}|w_{iv}| + \sum_{u\in N(j)\setminus\{i\}}|w_{uj}|\bigr)$, omitting $\gamma$ inside the differentiated trigonometric factor of $w_{ij}\sin(\gamma w_{ij})$ in Eq.~(30). On a positive-weight four-cycle with edge weights $(0.01,10^{-4},10^{-4},10^{-4})$ at $\beta=\pi/8$ and $\gamma=2$, Eq.~(9) gives exact first-edge partial derivative $0.51999733$, exceeding the printed Eq.~(29) right-hand side $0.5 + 3(0.01)/2 + 2(2\times 10^{-4})/4 = 0.5151$. Restricting Lemma~2.1 to $0\le\gamma\le 1$ restores Eq.~(29) (a separate counterexample on $K_{4,4}$ addresses Lemma~2.2 of the same paper).

\bibliographystyle{unsrtnat}
\bibliography{references}

\end{document}